\documentclass[10pt,twocolumn,letterpaper]{article}

\usepackage[letterpaper,margin=0.72in,columnsep=0.24in]{geometry}
\usepackage[T1]{fontenc}
\usepackage[utf8]{inputenc}
\usepackage{lmodern}
\usepackage{microtype}
\usepackage{booktabs}
\usepackage{tabularx}
\usepackage{array}
\usepackage{makecell}
\usepackage{graphicx}
\usepackage{amsmath,amssymb,mathtools}
\usepackage{placeins}
\usepackage[numbers,sort&compress]{natbib}
\usepackage[hidelinks]{hyperref}
\usepackage{xurl}
\newcolumntype{Y}{>{\raggedright\arraybackslash}X}
\newcolumntype{L}[1]{>{\raggedright\arraybackslash}p{#1}}
\newcolumntype{C}[1]{>{\centering\arraybackslash}p{#1}}
\newcommand{\Description}[1]{}
\newcommand{\keywords}[1]{\par\smallskip\noindent\textbf{Keywords: }#1\par}

\hypersetup{
  pdftitle={PEG-Bench: Auditing Predictive Rankings Against Post-Cost Performance},
  pdfauthor={Ke Wang and Yangyang Liang},
  pdfsubject={PEG-Bench arXiv preprint}
}

\title{PEG-Bench: Auditing Predictive Rankings Against Post-Cost Performance}

\author{%
  Ke Wang\textsuperscript{1,2}\thanks{Corresponding author. Code and results: \url{https://github.com/computational-decision-lab/peg-bench}.}
  \qquad Yangyang Liang\textsuperscript{3}\\[0.5em]
  \small\textsuperscript{1}Georgia Institute of Technology, Atlanta, Georgia, United States\\
  \small\textsuperscript{2}University of Cambridge, Cambridge, United Kingdom\\
  \small\textsuperscript{3}University of California, Irvine, United States\\[0.3em]
  \small\texttt{colinwang@gatech.edu}\quad
  \texttt{yangyangliang285@gmail.com}
}
\date{}

\begin{document}
\maketitle

\begin{abstract}
Forecasting leaderboards rank predictive performance, but model selection for cost-bearing decisions also depends on how predictions become actions. We introduce PEG-Bench, a protocol that compares predictive rankings with post-cost proxy performance and evaluates action mappings while holding forecasts fixed. We study 90 days of cryptocurrency limit-order-book data from two assets and two venues, using a chronological 60/15/15-day split, three forecast horizons, and two sampling views. The one-second view is primary; the book-depletion view is exploratory. LightGBM leads the predictive comparisons in all six settings. At 3 bps, the highest-scoring active method changes in four settings---two in each view---and the two unchanged settings have negative scores. All three positive leading estimates have day-level 95\% intervals spanning zero. In the one-second mapping analysis, a validation-selected combination of thresholding and smoothing substantially reduces LightGBM's turnover, although its post-cost proxy scores remain negative. Smoothing changes Kairos-64's h20 score from $-1.331$ to $0.927$. The ranking and mapping analyses use different aggregation, and ranking differences remain descriptive without paired inference. The scores apply exposures to forward-return labels rather than a portfolio return series, so the findings concern proxy performance rather than realized profitability. PEG-Bench makes the action rule, cost accounting, trading activity, and uncertainty explicit when assessing what a predictive improvement supports.
\end{abstract}


\section{Introduction}
\label{sec:introduction}

Which forecasting model should be selected when its predictions must become actions that incur transaction costs? A leaderboard identifies the strongest predictor under a chosen metric, but an action rule determines whether to trade, how much exposure to take, and when to change that exposure. These choices affect both the return associated with a forecast and the costs of acting on it. In financial forecasting, a predictive improvement therefore leaves a second question open: does the preferred predictor also have the highest post-cost performance under the specified decision rule?

The distinction between prediction quality and decision quality is well established. Smart Predict-then-Optimize and decision-focused learning incorporate downstream objectives into model training~\cite{elmachtoub2022spo,wilder2019decision}. The corresponding benchmarking problem is to specify the comparison: which outcomes depend on the predictor, which are sensitive to the action mapping, and which remain uncertain? A change in the highest-scoring method, a reliable difference between methods, and evidence of positive utility answer different questions. A benchmark should expose these distinctions rather than let a predictive ranking stand in for all three.

\begin{figure*}[t]
  \centering
  \includegraphics[width=\textwidth]{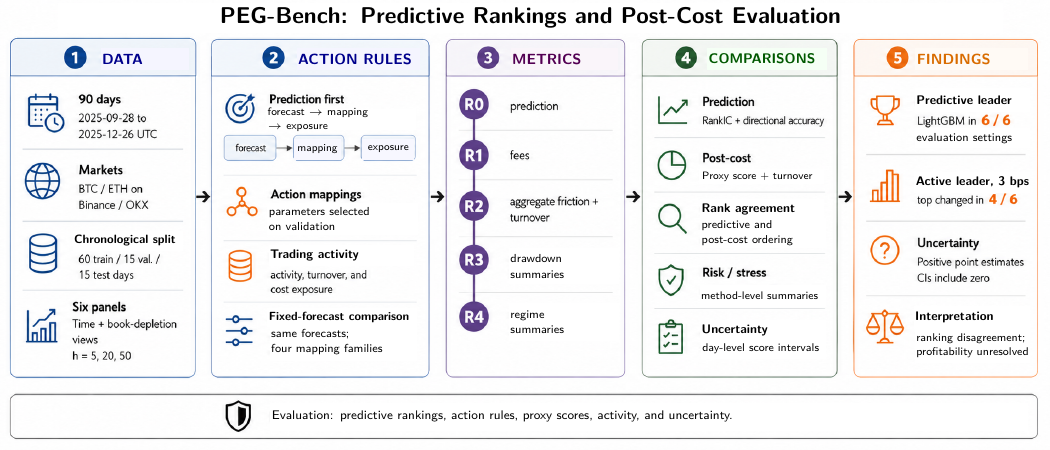}
  \caption{PEG-Bench evaluation overview. Common data and forecast-to-action rules connect predictive comparisons to post-cost proxy scores, trading activity, and uncertainty. The $R0$--$R4$ labels organize reporting quantities; they do not imply progressively complete execution models (Appendix~\ref{app:protocol}).}
  \Description{An evaluation overview showing data, action rules, prediction and cost metrics, evaluation summaries, and descriptive findings.}
  \label{fig:peg_bench_contract}
\end{figure*}

We introduce PEG-Bench, an evaluation protocol that links a predictive comparison to its forecast-to-action rule, cost convention, score aggregation, and uncertainty unit. The evaluator applies exposures to forward-return labels and deducts fee and impact proxies; the resulting score measures post-cost proxy performance. A complementary analysis holds each model's forecasts fixed, selects parameters within four mapping families on validation, and evaluates all families on test. Reporting trading activity alongside scores distinguishes an active comparison from an outcome obtained through inactivity. Figure~\ref{fig:peg_bench_contract} summarizes the evaluation, and Section~\ref{sec:accounting} defines the score.

We study a 90-day cryptocurrency limit-order-book (LOB) dataset covering BTCUSDT and ETHUSDT on Binance and OKX, divided chronologically into 60 training, 15 validation, and 15 test days. Three horizons in a one-second view form the primary comparison. A book-depletion view provides three exploratory settings because its final construction threshold is unavailable. All six settings share the same calendar period; they describe comparisons within this cryptocurrency case study.

The case study reveals a consistent predictive leader alongside different post-cost outcomes. LightGBM~\cite{lightgbm} leads the predictive comparisons in all six settings, but the leading active method changes in four at 3 bps. The two unchanged settings have negative scores, and all three positive leading estimates have day-level 95\% intervals spanning zero. The fixed-forecast analysis also reveals heterogeneous mapping responses: LightGBM's combined mapping sharply reduces turnover while its scores remain negative, whereas smoothing moves Kairos-64 h20 from a negative to a positive point estimate. These observations establish descriptive disagreement and mapping sensitivity. Different aggregation across the two analyses and the absence of paired inference leave the reliability and causes of the ranking differences unresolved.

PEG-Bench makes three contributions:
\begin{enumerate}
    \item a protocol for comparing predictive rankings with post-cost proxy performance under explicit action and accounting conventions;
    \item a cryptocurrency case study that distinguishes active-method ranking disagreement, fixed-forecast mapping sensitivity, and uncertainty about individual scores;
    \item a reference implementation and result summaries for inspecting score definitions and reconstructing the reported comparisons.
\end{enumerate}

\section{Evaluation Protocol}
\label{sec:contract}

\paragraph{Research questions.}
We address three questions. \textbf{RQ1}: does the predictive leader retain the highest active post-cost proxy score at 3 bps? \textbf{RQ2}: how does the observed leader vary across fee settings, and do individual score intervals support positive mean performance? \textbf{RQ3}: how do fixed-forecast outcomes vary across validation-selected action mappings?

\subsection{Data and Split}

The dataset spans 2025-09-28 to 2025-12-26 UTC and contains BTCUSDT and ETHUSDT on Binance and OKX. The four asset--venue combinations cover 360 asset--venue days in each sampling view. Forecast windows are constructed within daily asset--venue segments, which are combined into a view-level panel within each chronological split. Crossing two views with three horizons yields six panels over the same market period.

Training covers 2025-09-28--2025-11-26, validation 2025-11-27--2025-12-11, and testing 2025-12-12--2025-12-26. The 60 training days are used to fit models and preprocessing; the 15 validation days support model and mapping-parameter selection; the final 15 days supply test comparisons.

High-frequency observations are serially dependent, so the day is the uncertainty unit. The six panels share the same 15 test days and do not provide independent temporal replications. The one-second view is primary; book-depletion results are exploratory. Appendix Table~\ref{tab:design_controls} summarizes the comparisons supported by this design.

\subsection{Targets and Accounting}
\label{sec:accounting}

Let $m_t$ be the reconstructed mid-price at bar $t$. The benchmark target is the forward log return
\begin{equation}
\label{eq:target}
y_t^{(h)}=\log m_{t+h}-\log m_t, \qquad h\in\{5,20,50\}.
\end{equation}
Here $h$ counts bars. The time view uses one-second states, so $h=20$ spans 20 seconds. The book-depletion view, labeled \emph{Volume} in the tables, accumulates decreases in resting size and measures horizons in its own bar units. Its final construction threshold is unavailable, precluding elapsed-time comparability and exact reconstruction. Appendix~\ref{app:sampling} distinguishes the reference constructor from the configuration of the evaluated data.

\paragraph{Per-window score.}
At prediction window $i$, exposure $q_i\in[-1,1]$ and implemented position change $d_i$ yield the proxy contribution
\begin{equation}
\label{eq:proxy}
p_i=q_i y_i^{(h)}-\frac{f+I_i}{10^4}|d_i|,
\end{equation}
where $f$ is the fee in basis points and $I_i$ is a depth/volatility impact proxy. We report fees of 0, 1, 3, 5, and 10 bps, with 3 bps as the primary setting. The contribution uses the $h$-bar forward label at each prediction window, without reconciling overlapping labels into portfolio holding or mark-to-market accounting. The impact-volatility term also includes the current forward label. Equation~\ref{eq:proxy} therefore defines an ex-post score contribution, not a realized portfolio return. Appendix~\ref{app:accounting} specifies impact and position-reset conventions.

\paragraph{Score and aggregation.}
For a segment containing $N$ finite contributions, the post-cost proxy score is
\begin{equation}
\label{eq:score}
S=\sqrt{\min(P,N)}\,\frac{\bar p}{s_0(p)},
\end{equation}
where $s_0$ is the population standard deviation and $P=365\times24\times60\times60$ is the reference scaling cap. Empty or effectively constant series receive zero. The multiplier depends on sample count, not portfolio-return annualization. In the main comparison, positions reset for each date and asset--venue segment. Segment scores are averaged within each date, then across the 15 test dates. RankIC pools predictions within each date before averaging dates. A pooled-path score would be a different estimator.

Individual 95\% intervals use 1,000 resamples, with replacement, of the 15 daily scalar scores and percentile limits for their mean. This resamples daily scores, not return paths. A difference between methods requires paired outcomes on common dates, which are unavailable for all models. Ranking differences are therefore descriptive; inference about a test-selected leader would additionally need to account for selection.

\subsection{Forecast-to-Action Mappings}

For forecast $\hat y_i$, the sign mapping uses $b_i=\operatorname{sign}(\hat y_i)$; thresholding instead uses $b_i=\operatorname{sign}(\hat y_i)\mathbf1\{|\hat y_i|>f/10^4+\delta\}$. Smoothing gives the target $a_i=\rho a_{i-1}+(1-\rho)b_i$, initialized at $a_0=0$; the requested position change is $u_i=a_i-a_{i-1}$. Positions follow these targets unless interrupted by risk resets (Appendix~\ref{app:accounting}). The reference defaults are $\delta=0$ and $\rho=0.9$; the summaries do not establish these settings for every historical run.

The fixed-forecast analysis compares four families: raw signs, cost thresholding, smoothing of signs, and thresholding plus smoothing. Parameters are selected separately within each family on validation, and all four test outcomes are reported. The combined family maximizes $S_{\rm val}-\lambda T_{\rm val}/N_{\rm val}$, where $T$ is turnover; the other families maximize $S_{\rm val}$. Because the combined family also changes the selection criterion, the comparison is not a factorial ablation of thresholding and smoothing.

The mapping analysis evaluates each concatenated split without resets between dates or asset--venue segments. Its scores measure mapping sensitivity under that aggregation and cannot replace the daily-averaged main scores. Fee scans also rebuild thresholded actions at each fee level, with risk controls able to change positions further. They measure joint mapping/cost sensitivity; isolating costs would require fixed positions.

\subsection{Rankings and Evaluation Metrics}

Predictive comparisons use RankIC, the Spearman correlation between predictions and forward targets, with directional accuracy as a supplementary metric. The main post-cost comparison includes methods with both predictive and post-cost results, ranks their 3 bps proxy scores, and excludes zero-turnover outcomes. We report the leading active method, its score and individual interval, alongside activity, drawdown, and stress summaries. Inactivity is considered separately from taking market exposure.

Supplementary rank-agreement metrics retain zero-turnover outcomes and use all common methods: five per time panel and four per volume panel. Metric Gap is the Pearson correlation between RankIC and proxy scores; Kendall $\tau_b$ preserves ties. The top-method disagreement indicator is $\RR@1=\mathbf 1[\operatorname{Top}_1(R0)\ne\operatorname{Top}_1(\text{post-cost})]$, with method identifier breaking exact top-score ties deterministically. Here $R0$ denotes the predictive comparison. These metrics answer a different question from the active-only ranking (Appendix Table~\ref{tab:gap_audit}).

\subsection{Predictors}
\label{sec:method_panel}

We compare a linear model (Ridge), histogram and gradient-boosted trees (HistGBM and LightGBM), a LOB-native convolutional--recurrent model (DeepLOB~\cite{deeplob}), and a tokenized predictor (Kairos-64). Kairos-64 combines a single-level, 64-code VQ-VAE representation with a Transformer regressor. All five models have time-view results; DeepLOB has no book-depletion result. Table~\ref{tab:method_admission} gives inputs and context lengths. This compact pool compares different predictor families without changing forecasts across mapping conditions.

\begin{table*}[t]
\centering
\scriptsize
\setlength{\tabcolsep}{4pt}
\renewcommand{\arraystretch}{1.18}
\begin{tabularx}{0.98\textwidth}{@{}L{2.00cm}Y C{1.60cm}L{3.30cm}@{}}
\toprule
Model & Input and predictor & Context (bars) & Sampling views \\
\midrule
Ridge & Token-window linear regressor & 64 & Time and book-depletion \\
\addlinespace[1.5pt]
HistGBM & Token-window histogram boosting & 64 & Time and book-depletion \\
\addlinespace[1.5pt]
LightGBM & LOB-feature gradient boosting & 64 & Time and book-depletion \\
\addlinespace[1.5pt]
DeepLOB~\cite{deeplob} & LOB-native convolutional--recurrent predictor & 50 & Time \\
\addlinespace[1.5pt]
Kairos-64 & Single-level 64-code VQ-VAE representation\newline with Transformer regressor & 64 & Time and book-depletion \\
\bottomrule
\end{tabularx}
\caption{Evaluated predictors, input context, and sampling views. Book-depletion results are exploratory; context lengths count bars in the corresponding view.}
\label{tab:method_admission}
\end{table*}

\section{Results}
\label{sec:results}

\subsection{A Consistent Predictive Leader}

\begin{figure*}[t]
  \centering
  \includegraphics[width=0.92\textwidth]{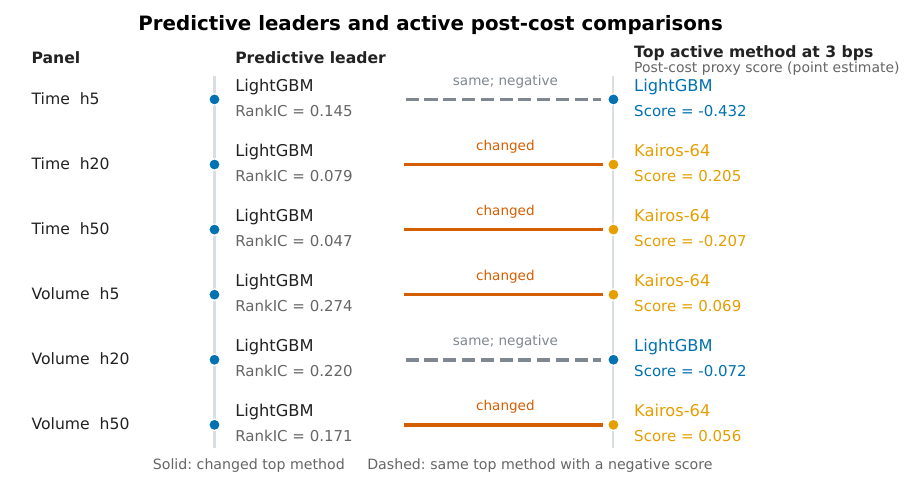}
  \caption{Predictive and active post-cost leaders at 3 bps. LightGBM leads the predictive comparison in every panel. The active leader changes in two of the three primary time panels and two of the three exploratory book-depletion panels; the two unchanged panels have negative scores. Every positive leading estimate has a day-level interval spanning zero. These individual intervals do not test differences between methods.}
  \Description{A slopegraph comparing the predictive leader, LightGBM, with the leading active method at 3 bps across six settings. Four settings have a different active leader, and the two unchanged settings have negative scores.}
  \label{fig:winner_shift}
\end{figure*}

LightGBM has the highest RankIC among the evaluated candidates in all six panels (Figure~\ref{fig:winner_shift}; Table~\ref{tab:clean_active}). Across the three primary time horizons, its RankIC declines from 0.145 to 0.047, with directional accuracy from 54.7\% to 52.2\%. The exploratory book-depletion panels extend the observed range to RankIC 0.274 and accuracy 60.8\%. The predictive leader is consistent within this common period.

\begin{table*}[t]
\centering
\scriptsize
\setlength{\tabcolsep}{2pt}
\begin{tabularx}{0.98\textwidth}{@{}L{1.65cm}C{1.17cm}C{0.72cm}C{1.45cm}L{1.70cm}C{1.02cm}C{1.06cm}Y@{}}
\toprule
\thead{Panel} & \thead{RankIC} & \thead{DA\\(\%)} & \thead{LightGBM\\3 bps score} & \thead{Active\\3 bps top} & \thead{Top\\score} & \thead{$\Delta$\\score} & \thead{Top-method day-block\\95\% CI} \\
\midrule
Time h5 & 0.145 & 54.7 & -0.432 & LightGBM & -0.432 & 0.000 & [$-0.630$, $-0.239$] \\
Time h20 & 0.079 & 54.0 & -0.373 & Kairos-64 & 0.205 & 0.578 & [$-0.137$, $0.613$] \\
Time h50 & 0.047 & 52.2 & -0.865 & Kairos-64 & -0.207 & 0.658 & [$-0.529$, $0.096$] \\
Volume h5\textsuperscript{$\dagger$} & 0.274 & 60.8 & -0.252 & Kairos-64 & 0.069 & 0.322 & [$-0.174$, $0.325$] \\
Volume h20\textsuperscript{$\dagger$} & 0.220 & 58.8 & -0.072 & LightGBM & -0.072 & 0.000 & N/A\textsuperscript{*} \\
Volume h50\textsuperscript{$\dagger$} & 0.171 & 57.2 & -1.429 & Kairos-64 & 0.056 & 1.485 & [$-0.256$, $0.378$] \\
\bottomrule
\end{tabularx}
\caption{Predictive and active post-cost leaders at 3 bps. RankIC and directional accuracy (DA) refer to LightGBM, the predictive leader in every panel. Proxy scores average segment scores within dates, then across dates. $\Delta$ is the leading active score minus LightGBM's score, computed before rounding. Paired intervals for $\Delta$ are unavailable; the displayed individual intervals do not test ranking differences. \textsuperscript{$\dagger$}Book-depletion panels are exploratory. \textsuperscript{*}Volume h20 has no interval corresponding to its main score (Appendix Table~\ref{tab:day_block_ci}).}
\label{tab:clean_active}
\end{table*}

\subsection{Post-Cost Ordering and Its Uncertainty}

At 3 bps, Kairos-64 has the highest active score in Time $h=20$ and $h=50$, exceeding LightGBM by 0.578 and 0.658, respectively. LightGBM retains the lead at $h=5$ with a score of $-0.432$. The exploratory book-depletion panels show two further changes in the leading method and one unchanged negative estimate. These point differences describe the observed ordering; paired confidence intervals are unavailable.

The leading method and the sign of its score answer different questions. Time $h=20$ has a positive leading estimate, but its day-level interval spans zero, as do the intervals for both positive exploratory leaders. The available intervals therefore leave a positive mean daily score unresolved in all three cases. Volume $h=20$ has no comparable interval for its main score of $-0.072$: the available interval [$-0.331,0.012$] belongs to a separate estimate of $-0.149$ (Appendix Table~\ref{tab:day_block_ci}).

Including zero-turnover outcomes changes the comparison: the supplementary analysis reports $\RR@1=1$ in every panel (Appendix Table~\ref{tab:gap_audit}). Across fee settings, the aggregate summary reports 5, 4, 4, and 4 changes in the leading method at 1, 3, 5, and 10 bps, respectively (Appendix Table~\ref{tab:cost_ladder}). Thresholds and risk paths can vary with the fee, so these counts measure joint mapping/cost sensitivity.

Together, these comparisons show that a consistent predictive leader can coexist with a different active post-cost leader (RQ1). Leader identities vary across fee settings, while individual intervals at 3 bps leave positive leading scores unresolved (RQ2). The evidence establishes observed disagreement, without establishing a statistically reliable difference between models.

\subsection{Fixed-Forecast Mapping Sensitivity}

We compare four mapping families for all five models at Time $h\in\{5,20,50\}$. Table~\ref{tab:time_mapping_audit} presents LightGBM and Kairos-64, the predictive and active-score leaders; Appendix Tables~\ref{tab:time_mapping_h5}--\ref{tab:time_mapping_h50} give the complete model comparison. Parameters are selected within each family on validation, and all families are reported on test. This analysis uses the split-concatenated aggregation defined in Section~\ref{sec:accounting}, so its scores measure mapping sensitivity separately from the daily-averaged ranking in Table~\ref{tab:clean_active}.

\begin{table*}[t]
\centering\footnotesize
\setlength{\tabcolsep}{7pt}
\begin{tabular}{@{}cllrrrr@{}}
\toprule
$h$ & Model & Mapping family & Val. criterion & Test $S$ & Net proxy & Turnover \\
\midrule
5 & LightGBM & Sign & -19.808 & -19.337 & -0.2002 & 1022.000 \\
5 & LightGBM & Threshold & -8.078 & -6.026 & -0.0356 & 108.000 \\
5 & LightGBM & Smoothing & -19.808 & -19.337 & -0.2002 & 1022.000 \\
5 & LightGBM & Combined & -4.190 & -3.148 & -0.0031 & 10.425 \\
5 & Kairos-64 & Sign & -3.838 & -5.003 & -0.1962 & 722.000 \\
5 & Kairos-64 & Threshold & -4.643 & -5.451 & -0.1964 & 848.000 \\
5 & Kairos-64 & Smoothing & -2.754 & -4.143 & -0.1961 & 449.182 \\
5 & Kairos-64 & Combined & -3.027 & -4.269 & -0.1961 & 474.000 \\
\midrule
20 & LightGBM & Sign & -16.469 & -16.357 & -0.2004 & 1018.000 \\
20 & LightGBM & Threshold & -8.421 & -6.338 & -0.1083 & 410.000 \\
20 & LightGBM & Smoothing & -16.469 & -16.357 & -0.2004 & 1018.000 \\
20 & LightGBM & Combined & -3.538 & -3.664 & -0.0123 & 34.078 \\
20 & Kairos-64 & Sign & 0.096 & -1.331 & -0.1352 & 1136.000 \\
20 & Kairos-64 & Threshold & 0.096 & -1.320 & -0.1331 & 888.000 \\
20 & Kairos-64 & Smoothing & 0.109 & 0.927 & 0.1199 & 122.002 \\
20 & Kairos-64 & Combined & 0.109 & 0.871 & 0.1124 & 149.149 \\
\midrule
50 & LightGBM & Sign & -12.440 & -11.646 & -0.1974 & 994.000 \\
50 & LightGBM & Threshold & -8.114 & -7.647 & -0.1967 & 880.000 \\
50 & LightGBM & Smoothing & -12.440 & -11.646 & -0.1974 & 994.000 \\
50 & LightGBM & Combined & -6.121 & -5.638 & -0.0496 & 197.457 \\
50 & Kairos-64 & Sign & -1.732 & -1.142 & -0.1007 & 2.000 \\
50 & Kairos-64 & Threshold & -1.732 & -1.142 & -0.1007 & 2.000 \\
50 & Kairos-64 & Smoothing & -1.694 & -1.135 & -0.1000 & 2.000 \\
50 & Kairos-64 & Combined & -1.694 & -1.135 & -0.1000 & 2.000 \\
\bottomrule
\end{tabular}
\caption{Fixed-forecast mapping comparison at 3 bps for LightGBM and Kairos-64. Parameters are selected within each family on validation; all four families are reported on test. Combined uses thresholding, smoothing, and the validation criterion $S_{\rm val}-\lambda T_{\rm val}/N_{\rm val}$; other families use $S_{\rm val}$. Net proxy is $\sum_i p_i$; turnover sums absolute position changes. Scores use split-concatenated aggregation, differ from the daily-averaged scores in Table~\ref{tab:clean_active}, and have no corresponding intervals. Appendix Tables~\ref{tab:time_mapping_h5}--\ref{tab:time_mapping_h50} give all five models and selected parameters.}
\label{tab:time_mapping_audit}
\end{table*}

LightGBM's combined mapping reduces turnover from 1022 to 10.425 at $h=5$, from 1018 to 34.078 at $h=20$, and from 994 to 197.457 at $h=50$. Its scores improve from $-19.337$, $-16.357$, and $-11.646$ to $-3.148$, $-3.664$, and $-5.638$, respectively, but remain negative. Validation selects $\rho=0$ for smoothing alone at every horizon, reproducing raw signs. The turnover reductions therefore concern the combined mapping, which also uses a turnover-penalized selection criterion.

Kairos-64 responds differently. At $h=20$, smoothing changes its score from $-1.331$ to $0.927$ and turnover from 1136 to 122.002; the combined family reaches $0.871$. At $h=5$, every family remains negative. At $h=50$, smoothing changes the score only from $-1.142$ to $-1.135$, with turnover unchanged at 2. The mapping analysis has no corresponding uncertainty estimates for these positive scores. Appendix~\ref{app:wrapper_audit} reports supplementary Volume $h=20$ comparisons and a separate post-hoc sensitivity envelope.

Fixed-forecast outcomes thus vary with the mapping family, model, and horizon (RQ3). Lower turnover can accompany a higher but negative score, a positive point estimate, or little change. This comparison demonstrates mapping sensitivity under its own accounting convention. Its different aggregation and missing paired uncertainty leave the causes of the main ranking differences unresolved.

\section{Discussion}
\label{sec:implications}

\paragraph{The comparison includes the action rule.}
A predictive leaderboard specifies only part of a downstream model comparison. The case study shows why the action rule, accounting, and activity belong alongside the predictor: the predictive leader differs from the active post-cost leader in two primary settings, while fixed forecasts produce heterogeneous responses to mapping changes. Aggregation also changes the quantity being measured. Averaging segment scores within dates and scoring a concatenated split are different estimators, even when both apply Equation~\ref{eq:score}.

\paragraph{Predictive strength provides an informative baseline.}
LightGBM is the strongest measured predictor in this pool, making it an informative comparator for downstream evaluation. Its negative mapping scores also show that a substantial reduction in turnover does not by itself establish positive performance. Kairos-64's horizon-dependent response reinforces the need to evaluate each predictor together with its specified mapping, rather than infer downstream value from model family or predictive rank alone.

\paragraph{Disagreement, reliability, and positive performance.}
These are distinct evaluation questions. A different leading method establishes observed disagreement; paired differences on common dates would assess its reliability; comparison against inactivity would assess whether taking exposure improves the score. Individual intervals address none of the first two questions. This distinction follows the broader finding that uncertainty can change conclusions drawn from benchmark point estimates~\cite{agarwal2021precipice}. In financial data, matched methods and asset--venue streams must also share the resampling dates to preserve common market shocks.

\section{Related Work}
\label{sec:related_work}

\paragraph{Prediction and decision objectives.}
Smart Predict-then-Optimize~\cite{elmachtoub2022spo} and decision-focused learning~\cite{wilder2019decision} incorporate downstream objectives into learning. They establish that prediction quality and decision quality need not coincide. PEG-Bench studies the corresponding benchmarking question by comparing predictive rankings with explicitly defined post-cost proxy scores and by varying action mappings while holding forecasts fixed.

\paragraph{Financial models and evaluation environments.}
TFB~\cite{tfb} compares time-series forecasting methods. DeepLOB and TABL~\cite{deeplob,tabl} model LOB prediction, while iTransformer, TimesFM, and Kronos~\cite{itransformer,timesfm,kronos} study general or financial forecasting. LOB-Bench~\cite{lobbench2025} evaluates generative LOB fidelity. Financial-RL frameworks such as FinRL-Meta and TradeMaster~\cite{finrlmeta,trademaster} provide policy-learning environments, and HftBacktest~\cite{hftbacktest_docs} provides exchange-replay infrastructure. PEG-Bench focuses on the comparison between predictive ordering and the score attached to a specified action mapping. Richer replay environments would permit this comparison under more complete execution accounting.

\paragraph{Reliable benchmark comparison.}
Agarwal et al.~\cite{agarwal2021precipice} show how uncertainty affects conclusions drawn from aggregate reinforcement-learning scores. Our setting shares the need to distinguish point estimates from reliable comparisons, but financial time series require resampling that accounts for temporal dependence and common market shocks. Individual model intervals and a test-selected leader are insufficient to establish a reliable ranking change.

\section{Limitations}
\label{sec:limitations}

\paragraph{Statistical evidence.}
The six panels share 15 test dates. Resampling daily scalar scores retains within-day aggregation but does not model dependence between dates. Matched daily outcomes for all methods are unavailable, preventing paired difference intervals and ranking frequencies; the mapping analysis has no corresponding intervals. Selecting a leading method on test adds a selection effect. The reported ranking differences remain descriptive, and the panels do not provide independent temporal replications.

\paragraph{Empirical scope.}
The study covers BTC/ETH on Binance/OKX over one 90-day period and five predictors. It does not test persistence across periods, liquidity tiers, or asset classes. The missing book-depletion threshold makes that view exploratory. The mapping analysis also carries state across dates and asset--venue boundaries, and its combined family changes the validation objective. It measures sensitivity under those conventions without isolating the cause of the primary ranking differences.

\paragraph{Score interpretation.}
The score applies exposure to forward labels without portfolio holding or overlap accounting, and its scale depends on sample count. The impact proxy includes the current forward target, so it uses information unavailable at decision time. Risk resets and liquidation lack complete closing charges; terminal closing costs are absent. Queue priority, latency, order-dependent fills, and endogenous impact are unmodeled. Positive proxy scores therefore do not establish executable profitability, and complete portfolio or venue-specific accounting may change the ordering.

\paragraph{Reproducibility.}
The code and result summaries support evaluator inspection and table reconstruction. Matched forecast and market arrays, complete window indices, and per-run configurations for the reported main comparisons are unavailable, preventing score-path replay. Access to licensed market data alone would not recover the missing predictions. Appendix~\ref{app:availability} specifies the available reconstruction targets.

\section{Conclusion}
\label{sec:conclusion}

PEG-Bench examines what predictive rankings support once forecasts are converted into actions with explicit costs. In a 90-day cryptocurrency case study, LightGBM leads every predictive comparison but differs from the highest-scoring active method in four of six settings, including two of the three primary time settings. Holding forecasts fixed reveals heterogeneous mapping responses: substantial turnover reductions can leave scores negative, and the same model can respond differently across horizons. These findings make the action rule and accounting convention necessary context for interpreting predictive improvements. They remain descriptive: paired ranking reliability is unresolved, and the forward-label proxy does not establish executable profitability. A stronger explanation of the disagreement requires common portfolio accounting, paired comparisons on matched dates, and evaluation in an additional period.

\bibliographystyle{unsrtnat}
\bibliography{references}

@inproceedings{lightgbm,
  author    = {Guolin Ke and Qi Meng and Thomas Finley and Taifeng Wang and Wei Chen and Weidong Ma and Qiwei Ye and Tie-Yan Liu},
  title     = {LightGBM: A Highly Efficient Gradient Boosting Decision Tree},
  booktitle = {Advances in Neural Information Processing Systems},
  volume    = {30},
  pages     = {3146--3154},
  publisher = {Curran Associates, Inc.},
  address   = {Long Beach, CA, USA},
  year      = {2017}
}

@article{deeplob,
  author  = {Zihao Zhang and Stefan Zohren and Stephen Roberts},
  title   = {DeepLOB: Deep Convolutional Neural Networks for Limit Order Books},
  journal = {IEEE Transactions on Signal Processing},
  volume  = {67},
  number  = {11},
  pages   = {3001--3012},
  year    = {2019}
}

@article{tabl,
  author  = {Duy{-}Thanh Tran and Alexandros Iosifidis and Jussi Kanniainen and Moncef Gabbouj},
  title   = {Temporal Attention-Augmented Bilinear Network for Financial Time-Series Data Analysis},
  journal = {IEEE Transactions on Neural Networks and Learning Systems},
  volume  = {30},
  number  = {5},
  pages   = {1407--1418},
  year    = {2019}
}

@article{tfb,
  author    = {Xiangfei Qiu and Jilin Hu and Lekui Zhou and Xingjian Wu and Junyang Du and Buang Zhang and Chenjuan Guo and Aoying Zhou and Christian S. Jensen and Zhenli Sheng and Bin Yang},
  title     = {{TFB}: Towards Comprehensive and Fair Benchmarking of Time Series Forecasting Methods},
  journal   = {Proceedings of the VLDB Endowment},
  volume    = {17},
  number    = {9},
  pages     = {2363--2377},
  publisher = {Association for Computing Machinery},
  doi       = {10.14778/3665844.3665863},
  year      = {2024}
}

@inproceedings{finrlmeta,
  author    = {Liu, Xiao-Yang and Xia, Ziyi and Rui, Jingyang and Gao, Jiechao and Yang, Hongyang and Zhu, Ming and Wang, Christina and Wang, Zhaoran and Guo, Jian},
  title     = {FinRL-Meta: Market Environments and Benchmarks for Data-Driven Financial Reinforcement Learning},
  booktitle = {Advances in Neural Information Processing Systems},
  volume    = {35},
  editor    = {S. Koyejo and S. Mohamed and A. Agarwal and D. Belgrave and K. Cho and A. Oh},
  pages     = {1835--1849},
  publisher = {Curran Associates, Inc.},
  doi       = {10.52202/068431-0134},
  url       = {https://proceedings.neurips.cc/paper_files/paper/2022/file/0bf54b80686d2c4dc0808c2e98d430f7-Paper-Datasets_and_Benchmarks.pdf},
  year      = {2022}
}

@inproceedings{trademaster,
  author    = {Sun, Shuo and Qin, Molei and Zhang, Wentao and Xia, Haochong and Zong, Chuqiao and Ying, Jie and Xie, Yonggang and Zhao, Lingxuan and Wang, Xinrun and An, Bo},
  title     = {TradeMaster: A Holistic Quantitative Trading Platform Empowered by Reinforcement Learning},
  booktitle = {Advances in Neural Information Processing Systems},
  volume    = {36},
  editor    = {A. Oh and T. Naumann and A. Globerson and K. Saenko and M. Hardt and S. Levine},
  pages     = {59047--59061},
  publisher = {Curran Associates, Inc.},
  doi       = {10.52202/075280-2576},
  url       = {https://proceedings.neurips.cc/paper_files/paper/2023/file/b8f6f7f2ba4137124ac976286eacb611-Paper-Datasets_and_Benchmarks.pdf},
  year      = {2023}
}

@inproceedings{itransformer,
  author    = {Yong Liu and Tengge Hu and Haoran Zhang and Haixu Wu and Shiyu Wang and Lintao Ma and Mingsheng Long},
  title     = {iTransformer: Inverted Transformers Are Effective for Time Series Forecasting},
  booktitle = {International Conference on Learning Representations},
  numpages  = {25},
  publisher = {OpenReview.net},
  address   = {Vienna, Austria},
  url       = {https://openreview.net/forum?id=JePfAI8fah},
  year      = {2024}
}

@inproceedings{timesfm,
  author    = {Abhimanyu Das and Weihao Kong and Rajat Sen and Yichen Zhou},
  title     = {A Decoder-Only Foundation Model for Time-Series Forecasting},
  booktitle = {Proceedings of the 41st International Conference on Machine Learning},
  series    = {Proceedings of Machine Learning Research},
  volume    = {235},
  pages     = {10148--10167},
  publisher = {PMLR},
  address   = {Vienna, Austria},
  url       = {https://proceedings.mlr.press/v235/das24c.html},
  year      = {2024}
}

@inproceedings{lobbench2025,
  author    = {Nagy, Peer and Frey, Sascha Yves and Li, Kang and Sarkar, Bidipta and Vyetrenko, Svitlana and Zohren, Stefan and Calinescu, Ani and Foerster, Jakob Nicolaus},
  title     = {{LOB}-Bench: Benchmarking Generative {AI} for Finance - an Application to Limit Order Book Data},
  booktitle = {Proceedings of the 42nd International Conference on Machine Learning},
  pages     = {45437--45460},
  year      = {2025},
  editor    = {Singh, Aarti and Fazel, Maryam and Hsu, Daniel and Lacoste-Julien, Simon and Berkenkamp, Felix and Maharaj, Tegan and Wagstaff, Kiri and Zhu, Jerry},
  volume    = {267},
  series    = {Proceedings of Machine Learning Research},
  month     = {13--19 Jul},
  publisher = {PMLR},
  url       = {https://proceedings.mlr.press/v267/nagy25a.html}
}

@article{elmachtoub2022spo,
  author  = {Elmachtoub, Adam N. and Grigas, Paul},
  title   = {Smart ``Predict, then Optimize''},
  journal = {Management Science},
  volume  = {68},
  number  = {1},
  pages   = {9--26},
  year    = {2022},
  doi     = {10.1287/mnsc.2020.3922}
}

@inproceedings{agarwal2021precipice,
  author    = {Rishabh Agarwal and Max Schwarzer and Pablo Samuel Castro and Aaron Courville and Marc G. Bellemare},
  title     = {Deep Reinforcement Learning at the Edge of the Statistical Precipice},
  booktitle = {Advances in Neural Information Processing Systems},
  volume    = {34},
  pages     = {29304--29320},
  year      = {2021},
  publisher = {Curran Associates, Inc.}
}

@article{wilder2019decision,
  author  = {Wilder, Bryan and Dilkina, Bistra and Tambe, Milind},
  title   = {Melding the Data-Decisions Pipeline: Decision-Focused Learning for Combinatorial Optimization},
  journal = {Proceedings of the AAAI Conference on Artificial Intelligence},
  volume  = {33},
  number  = {1},
  pages   = {1658--1665},
  year    = {2019},
  doi     = {10.1609/aaai.v33i01.33011658}
}

@misc{hftbacktest_docs,
  author       = {{HftBacktest Developers}},
  title        = {HftBacktest: High-Frequency Trading Backtesting Tool},
  year         = {2025},
  howpublished = {\url{https://hftbacktest.readthedocs.io/}}
}

@article{kronos,
  author  = {Yu Shi and Zongliang Fu and Shuo Chen and Bohan Zhao and Wei Xu and Changshui Zhang and Jian Li},
  title   = {Kronos: A Foundation Model for the Language of Financial Markets},
  journal = {Proceedings of the AAAI Conference on Artificial Intelligence},
  volume  = {40},
  number  = {30},
  pages   = {25366--25373},
  year    = {2026},
  doi     = {10.1609/aaai.v40i30.39730},
  url     = {https://ojs.aaai.org/index.php/AAAI/article/view/39730}
}

\clearpage
\appendix

\section{Additional Evaluation Details}
\label{app:protocol}

\begin{table*}[t]
\centering
\footnotesize
\setlength{\tabcolsep}{4pt}
\begin{tabularx}{0.98\textwidth}{@{}L{2.5cm}L{5.0cm}Y@{}}
\toprule
Design choice & Comparison enabled & Scope \\
\midrule
Common 90-day period & Compares models over the same chronological splits and market dates. & One period; the six panels share the test dates. \\
BTC/ETH on Binance/OKX & Includes four asset--venue streams in each view, with daily segment boundaries. & Two assets and two venues. \\
60/15/15-day split & Separates model fitting, validation selection, and testing. & Fifteen test days for uncertainty estimates. \\
Two views, three horizons & Compares $h\in\{5,20,50\}$ in one-second and book-depletion bars. & One-second results are primary; the book-depletion threshold is unavailable. \\
3 bps primary fee; 0--10 bps sensitivity & Compares predictive and active post-cost leaders at a common fee, with additional fee settings. & Actions can change with the fee; sensitivity is joint with the mapping. \\
Four fixed-forecast mappings & Compares signs, thresholding, smoothing, and their combination with validation-selected parameters. & Split-concatenated scores; the combined family also changes the selection criterion. \\
\bottomrule
\end{tabularx}
\caption{Evaluation design and scope of the resulting comparisons.}
\label{tab:design_controls}
\end{table*}

\subsection{Sampling and Reporting Quantities}
\label{app:sampling}

The reference book-depletion constructor accumulates positive decreases in resting bid and ask volume across book updates, multiplies them by the current mid-price, and closes a bar when the accumulated notional reaches a threshold. These decreases can include executions and cancellations; the view is not a measure of executed trade volume. The reference default is 1,000,000 USDT, but the final data-construction threshold is unavailable. The default cannot be assumed to describe the evaluated data.

The $R0$--$R4$ labels organize reporting quantities. $R0$ denotes predictive metrics, $R1$ explicit fees, $R2$ aggregate friction and turnover, $R3$ drawdown and other path-risk summaries, and $R4$ regime-conditioned stress summaries. The 3 bps ranking uses only the proxy score among active methods; risk and stress summaries are not additional ranking objectives. No stage-wise ablation establishes how much each cost or risk component contributes to the ordering.

\subsection{Reference Accounting}
\label{app:accounting}

The following definitions describe the reference evaluator associated with the reported time-view summaries. They specify the score and its aggregation but do not recover all historical per-run configurations or missing forecast arrays. The code version and reconstruction scope are given in Appendix~\ref{app:availability}.

\paragraph{Window clock and positions.}
Each prediction window has a target index, forward return, timestamp, and asset--venue identifier. The time-view horizon counts seconds, whereas simulation steps count retained prediction windows; exact strides and indices for every historical result are unavailable. Forecasts map to smoothed targets $a_i$, with requested changes $u_i=a_i-a_{i-1}$. From internal position $v_{i-1}$, the simulator sets $q_i=\operatorname{clip}(v_{i-1}+u_i,-1,1)$ and charges $d_i=q_i-v_{i-1}$ before scoring $q_i y_i^{(h)}$. Consecutive labels are not converted to a one-step return stream, and the forecast horizon does not specify an $h$-step holding schedule.

\paragraph{Fees and simplified impact.}
Visible depth is $D_i=\sum\exp(\ell_i)$ over the LOB log-volume channel. Under the default square-root impact mode,
\begin{align}
\sigma_i&=s_0\bigl(y_{\max(1,i-19):i}^{(h)}\bigr),\\
I_i&=\operatorname{clip}\!\left(10^4\gamma
\sqrt{\frac{|d_i|}{\max(D_i,10^{-6})}}
\max(\sigma_i,10^{-6}),0,25\right),
\end{align}
with default $\gamma=0.1$. Equation~\ref{eq:proxy} charges $(f+I_i)|d_i|/10^4$. This is a normalized exposure/depth proxy without monetary order sizing or a calibrated capacity model. Because $\sigma_i$ includes the current forward target, the friction calculation uses information unavailable at action time. It is an ex-post proxy convention. Each fee setting rebuilds thresholded actions; realized positions may also change through risk controls.

\paragraph{Risk and summary statistics.}
The R3/R4 defaults set an internal position reset at drawdown 0.10 and liquidation at 0.20. The triggering loss remains in the series; liquidation stops evaluation and pads the remaining contributions and positions with zeros. Internal resets and liquidation do not generate complete charged closing fills, and there is no terminal close. Drawdown is computed from running peaks of the cumulative proxy contributions, without prepending an initial zero. Reported turnover is $\sum_i|q_i-q_{i-1}|$, with initial recorded position zero, so reset-related changes need not match fee-charged trade sizes.

Net proxy is $\sum_i p_i$. The metric function drops nonfinite contributions and uses population standard deviation in Equation~\ref{eq:score}; it returns zero if the series is empty, its mean or scale is nonfinite, or its standard deviation is at most $10^{-12}$. Simulator inputs replace nonfinite values with zero. The simulator passes $P=365\times24\times60\times60$, while the standalone metric default is $252\times24\times60\times60$; both cap the multiplier at the finite sample count. Timestamps do not determine this multiplier. The score therefore cannot be interpreted as an annualized Sharpe ratio at either sampling clock. Historical code and CSV fields retain names such as \texttt{sharpe}, \texttt{DeltaSharpe}, and \texttt{BestWrappedSharpe}; these denote the proxy score or its differences. Public figure and table labels use \emph{post-cost proxy score}.

\paragraph{Aggregation and uncertainty.}
The main generator sorts each date/asset--venue segment by timestamp, initializes its mapping and simulator from zero, and computes segment metrics. It averages those scalar metrics across asset--venue segments, then the benchmark evaluator averages daily values across test dates. Turnover, net proxy, and drawdown use the same scalar-averaging scheme. RankIC uses pooled daily predictions before averaging dates. The bootstrap samples these daily scalar values and averages them; it does not resimulate market paths. The historical mapping script instead passes an entire split's concatenated arrays to one evaluator call, carrying state across segment boundaries. These two aggregations must remain distinct.

\paragraph{Active and all-method rankings.}
The main comparison includes methods with both predictive and post-cost results and excludes zero-turnover outcomes. The supplementary comparison retains these outcomes and asks whether the predictive leader remains top under post-cost sorting (Table~\ref{tab:gap_audit}). Pearson and Kendall statistics use raw scores, with $\tau_b$ preserving ties; method identifier breaks ties only for RR@1. There are five common candidates per time panel and four per volume panel. The inclusion of inactivity changes the question being answered, so the two comparisons remain separate.

\begin{table}[t]
\centering
\footnotesize
\setlength{\tabcolsep}{4pt}
\begin{tabular}{@{}lcC{1.05cm}C{1.20cm}C{0.85cm}C{0.70cm}@{}}
\toprule
\thead{Panel} & \thead{$h$} & \multicolumn{1}{c}{\thead{Metric\\Gap}} & \multicolumn{1}{c}{\thead{Kendall\\$\tau_b$}} & \multicolumn{1}{c}{\thead{RR@1}} & \thead{$n$} \\
\midrule
Time & 5 & 0.228 & -0.316 & 1.000 & 5 \\
Time & 20 & 0.200 & -0.105 & 1.000 & 5 \\
Time & 50 & -0.044 & -0.200 & 1.000 & 5 \\
Volume & 5 & -0.978 & -0.913 & 1.000 & 4 \\
Volume & 20 & 0.161 & -0.548 & 1.000 & 4 \\
Volume & 50 & -0.994 & -1.000 & 1.000 & 4 \\
\bottomrule
\end{tabular}
\caption{Supplementary rank agreement including zero-turnover outcomes; $n$ is the number of common methods. Metric Gap is the Pearson correlation between RankIC and 3 bps proxy scores; Kendall $\tau_b$ preserves ties. RR@1 indicates top-method disagreement, with method identifier breaking exact ties. Including inactivity distinguishes this comparison from Table~\ref{tab:clean_active}.}
\label{tab:gap_audit}
\end{table}

\section{Supplementary Results}
\label{app:wrapper_audit}

\subsection{Complete Time-View Mapping Comparison}

Tables~\ref{tab:time_mapping_h5}--\ref{tab:time_mapping_h50} report all four families for every time-view model. Additive threshold candidates use validation $|\hat y|$ at quantiles 0, 0.5, and 0.9, together with 0.1 times its 0.9 quantile, deduplicated after rounding. Smoothing searches $\rho\in\{0,0.5,0.75,0.9\}$; the combined family uses $\rho\in\{0.5,0.75,0.9\}$ and $\lambda\in\{0.1,0.25\}$. The first maximum validation criterion is retained on a tie. The turnover penalty affects parameter selection and is not an additional test-time cost. Full-precision parameters, validation criteria, and scores accompany the tables; the underlying historical prediction and action arrays are unavailable.

\begin{table*}[t]
\centering\scriptsize
\setlength{\tabcolsep}{4pt}
\begin{tabular}{@{}llrrrrrrr@{}}
\toprule
Model & Family & $\delta$ & $\rho$ & $\lambda$ & Val. criterion & Test $S$ & Net proxy & Turnover \\
\midrule
Ridge & Sign & 0 & 0.0 & 0.0 & -18.242 & -16.812 & -0.1987 & 990.000 \\
Ridge & Threshold & 0 & 0.0 & 0.0 & 0.000 & 0.000 & 0.0000 & 0.000 \\
Ridge & Smoothing & 0 & 0.9 & 0.0 & -7.974 & -8.823 & -0.1978 & 724.805 \\
Ridge & Combined & 0 & 0.5 & 0.1 & 0.000 & 0.000 & 0.0000 & 0.000 \\
\addlinespace[2pt]
HistGBM & Sign & 0 & 0.0 & 0.0 & -4.743 & -4.792 & -0.1512 & 808.000 \\
HistGBM & Threshold & $7.33\!\times\!10^{-8}$ & 0.0 & 0.0 & 0.000 & 0.000 & 0.0000 & 0.000 \\
HistGBM & Smoothing & 0 & 0.9 & 0.0 & -3.925 & -1.124 & -0.0665 & 557.646 \\
HistGBM & Combined & $7.33\!\times\!10^{-8}$ & 0.5 & 0.1 & 0.000 & 0.000 & 0.0000 & 0.000 \\
\addlinespace[2pt]
LightGBM & Sign & 0 & 0.0 & 0.0 & -19.808 & -19.337 & -0.2002 & 1022.000 \\
LightGBM & Threshold & $3.57\!\times\!10^{-5}$ & 0.0 & 0.0 & -8.078 & -6.026 & -0.0356 & 108.000 \\
LightGBM & Smoothing & 0 & 0.0 & 0.0 & -19.808 & -19.337 & -0.2002 & 1022.000 \\
LightGBM & Combined & $3.57\!\times\!10^{-5}$ & 0.9 & 0.1 & -4.190 & -3.148 & -0.0031 & 10.425 \\
\addlinespace[2pt]
DeepLOB & Sign & 0 & 0.0 & 0.0 & -19.642 & -18.757 & -0.2001 & 968.000 \\
DeepLOB & Threshold & $1.49\!\times\!10^{-8}$ & 0.0 & 0.0 & -22.114 & -21.350 & -0.2001 & 942.000 \\
DeepLOB & Smoothing & 0 & 0.0 & 0.0 & -19.642 & -18.757 & -0.2001 & 968.000 \\
DeepLOB & Combined & $1.49\!\times\!10^{-8}$ & 0.5 & 0.1 & -32.376 & -31.645 & -0.2001 & 817.800 \\
\addlinespace[2pt]
Kairos-64 & Sign & 0 & 0.0 & 0.0 & -3.838 & -5.003 & -0.1962 & 722.000 \\
Kairos-64 & Threshold & $1.19\!\times\!10^{-7}$ & 0.0 & 0.0 & -4.643 & -5.451 & -0.1964 & 848.000 \\
Kairos-64 & Smoothing & 0 & 0.9 & 0.0 & -2.754 & -4.143 & -0.1961 & 449.182 \\
Kairos-64 & Combined & $1.19\!\times\!10^{-7}$ & 0.9 & 0.1 & -3.027 & -4.269 & -0.1961 & 474.000 \\
\bottomrule
\end{tabular}
\caption{Time h5: complete fixed-forecast mapping comparison at 3 bps. Thresholds use $3/10^4+\delta$; smoothing acts on signs; Combined smooths thresholded signs and uses turnover-penalized validation selection. Sign has no fitted parameters, and $\rho=0$ reproduces the corresponding unsmoothed mapping. All dead-zone parameters are zero. Scores and aggregation follow Table~\ref{tab:time_mapping_audit}. The accompanying summaries provide full-precision parameters and results.}
\label{tab:time_mapping_h5}
\end{table*}

\begin{table*}[t]
\centering\scriptsize
\setlength{\tabcolsep}{4pt}
\begin{tabular}{@{}llrrrrrrr@{}}
\toprule
Model & Family & $\delta$ & $\rho$ & $\lambda$ & Val. criterion & Test $S$ & Net proxy & Turnover \\
\midrule
Ridge & Sign & 0 & 0.0 & 0.0 & -10.083 & -11.532 & -0.1948 & 970.000 \\
Ridge & Threshold & 0 & 0.0 & 0.0 & 0.000 & 0.000 & 0.0000 & 0.000 \\
Ridge & Smoothing & 0 & 0.9 & 0.0 & 0.613 & -3.909 & -0.1951 & 552.252 \\
Ridge & Combined & 0 & 0.5 & 0.1 & 0.000 & 0.000 & 0.0000 & 0.000 \\
\addlinespace[2pt]
HistGBM & Sign & 0 & 0.0 & 0.0 & 0.701 & -2.567 & -0.1509 & 614.000 \\
HistGBM & Threshold & $3.60\!\times\!10^{-9}$ & 0.0 & 0.0 & -1.354 & 0.000 & 0.0000 & 0.000 \\
HistGBM & Smoothing & 0 & 0.0 & 0.0 & 0.701 & -2.567 & -0.1509 & 614.000 \\
HistGBM & Combined & $3.60\!\times\!10^{-9}$ & 0.5 & 0.1 & -1.079 & 0.000 & 0.0000 & 0.000 \\
\addlinespace[2pt]
LightGBM & Sign & 0 & 0.0 & 0.0 & -16.469 & -16.357 & -0.2004 & 1018.000 \\
LightGBM & Threshold & $2.02\!\times\!10^{-5}$ & 0.0 & 0.0 & -8.421 & -6.338 & -0.1083 & 410.000 \\
LightGBM & Smoothing & 0 & 0.0 & 0.0 & -16.469 & -16.357 & -0.2004 & 1018.000 \\
LightGBM & Combined & $2.02\!\times\!10^{-5}$ & 0.9 & 0.1 & -3.538 & -3.664 & -0.0123 & 34.078 \\
\addlinespace[2pt]
DeepLOB & Sign & 0 & 0.0 & 0.0 & -15.526 & -14.314 & -0.2000 & 824.000 \\
DeepLOB & Threshold & $7.50\!\times\!10^{-9}$ & 0.0 & 0.0 & -17.578 & -16.201 & -0.1998 & 886.000 \\
DeepLOB & Smoothing & 0 & 0.9 & 0.0 & -13.692 & -14.000 & -0.2000 & 686.760 \\
DeepLOB & Combined & $7.37\!\times\!10^{-4}$ & 0.9 & 0.1 & -11.253 & -25.225 & -0.2000 & 702.926 \\
\addlinespace[2pt]
Kairos-64 & Sign & 0 & 0.0 & 0.0 & 0.096 & -1.331 & -0.1352 & 1136.000 \\
Kairos-64 & Threshold & $5.33\!\times\!10^{-7}$ & 0.0 & 0.0 & 0.096 & -1.320 & -0.1331 & 888.000 \\
Kairos-64 & Smoothing & 0 & 0.9 & 0.0 & 0.109 & 0.927 & 0.1199 & 122.002 \\
Kairos-64 & Combined & $5.33\!\times\!10^{-7}$ & 0.9 & 0.1 & 0.109 & 0.871 & 0.1124 & 149.149 \\
\bottomrule
\end{tabular}
\caption{Time h20: complete fixed-forecast mapping comparison at 3 bps. Thresholds use $3/10^4+\delta$; smoothing acts on signs; Combined smooths thresholded signs and uses turnover-penalized validation selection. Sign has no fitted parameters, and $\rho=0$ reproduces the corresponding unsmoothed mapping. All dead-zone parameters are zero. Scores and aggregation follow Table~\ref{tab:time_mapping_audit}. The accompanying summaries provide full-precision parameters and results.}
\label{tab:time_mapping_h20}
\end{table*}

\begin{table*}[t]
\centering\scriptsize
\setlength{\tabcolsep}{4pt}
\begin{tabular}{@{}llrrrrrrr@{}}
\toprule
Model & Family & $\delta$ & $\rho$ & $\lambda$ & Val. criterion & Test $S$ & Net proxy & Turnover \\
\midrule
Ridge & Sign & 0 & 0.0 & 0.0 & -11.511 & -11.875 & -0.1981 & 890.000 \\
Ridge & Threshold & $2.00\!\times\!10^{-10}$ & 0.0 & 0.0 & 0.000 & 0.000 & 0.0000 & 0.000 \\
Ridge & Smoothing & 0 & 0.0 & 0.0 & -11.511 & -11.875 & -0.1981 & 890.000 \\
Ridge & Combined & $2.00\!\times\!10^{-10}$ & 0.5 & 0.1 & 0.000 & 0.000 & 0.0000 & 0.000 \\
\addlinespace[2pt]
HistGBM & Sign & 0 & 0.0 & 0.0 & -2.096 & -0.091 & -0.0121 & 968.000 \\
HistGBM & Threshold & $2.44\!\times\!10^{-7}$ & 0.0 & 0.0 & -5.108 & -4.460 & -0.0386 & 118.000 \\
HistGBM & Smoothing & 0 & 0.0 & 0.0 & -2.096 & -0.091 & -0.0121 & 968.000 \\
HistGBM & Combined & $2.44\!\times\!10^{-7}$ & 0.9 & 0.1 & -2.715 & -0.945 & -0.0018 & 12.318 \\
\addlinespace[2pt]
LightGBM & Sign & 0 & 0.0 & 0.0 & -12.440 & -11.646 & -0.1974 & 994.000 \\
LightGBM & Threshold & $3.00\!\times\!10^{-10}$ & 0.0 & 0.0 & -8.114 & -7.647 & -0.1967 & 880.000 \\
LightGBM & Smoothing & 0 & 0.0 & 0.0 & -12.440 & -11.646 & -0.1974 & 994.000 \\
LightGBM & Combined & $6.51\!\times\!10^{-5}$ & 0.9 & 0.1 & -6.121 & -5.638 & -0.0496 & 197.457 \\
\addlinespace[2pt]
DeepLOB & Sign & 0 & 0.0 & 0.0 & -8.948 & -9.435 & -0.1997 & 860.000 \\
DeepLOB & Threshold & $7.50\!\times\!10^{-9}$ & 0.0 & 0.0 & -10.177 & -10.485 & -0.1989 & 816.000 \\
DeepLOB & Smoothing & 0 & 0.9 & 0.0 & -5.604 & -5.610 & -0.1989 & 495.111 \\
DeepLOB & Combined & $7.50\!\times\!10^{-9}$ & 0.9 & 0.1 & -5.533 & -6.397 & -0.1991 & 504.591 \\
\addlinespace[2pt]
Kairos-64 & Sign & 0 & 0.0 & 0.0 & -1.732 & -1.142 & -0.1007 & 2.000 \\
Kairos-64 & Threshold & $2.99\!\times\!10^{-4}$ & 0.0 & 0.0 & -1.732 & -1.142 & -0.1007 & 2.000 \\
Kairos-64 & Smoothing & 0 & 0.9 & 0.0 & -1.694 & -1.135 & -0.1000 & 2.000 \\
Kairos-64 & Combined & $2.99\!\times\!10^{-4}$ & 0.9 & 0.1 & -1.694 & -1.135 & -0.1000 & 2.000 \\
\bottomrule
\end{tabular}
\caption{Time h50: complete fixed-forecast mapping comparison at 3 bps. Thresholds use $3/10^4+\delta$; smoothing acts on signs; Combined smooths thresholded signs and uses turnover-penalized validation selection. Sign has no fitted parameters, and $\rho=0$ reproduces the corresponding unsmoothed mapping. All dead-zone parameters are zero. Scores and aggregation follow Table~\ref{tab:time_mapping_audit}. The accompanying summaries provide full-precision parameters and results.}
\label{tab:time_mapping_h50}
\end{table*}

\subsection{Exploratory Book-Depletion Comparison}

Table~\ref{tab:wrapper_attribution} gives the validation-selected Volume $h=20$ comparison. LightGBM changes from $-16.470$ to $0.629$, with turnover falling from 1178 to 3.760; Kairos-64 changes little and remains negative; Ridge reaches zero through inactivity. These exploratory scores use a separate evaluation path. In particular, LightGBM's score of $0.629$ is not an alternative estimate of its $-0.072$ main score.

\begin{table*}[t]
\centering
\footnotesize
\setlength{\tabcolsep}{4pt}
\begin{tabularx}{0.98\textwidth}{@{}L{1.50cm}C{1.00cm}C{1.00cm}C{1.05cm}C{1.15cm}C{1.15cm}L{2.60cm}Y@{}}
\toprule
Method & Raw test $S$ & Val. $S$ & Mapped test $S$ & Raw turn-\newline over & Mapped turn-\newline over & Action mapping & Interpretation \\
\midrule
LightGBM & -16.470 & -0.470 & 0.629 & 1178.000 & 3.760 & Threshold + smoothing + turnover-aware selection & Large score change; turnover falls sharply. \\
Kairos-64 & -1.632 & 0.422 & -1.627 & 2.000 & 2.000 & Threshold + smoothing + turnover-aware selection & Remains negative with a small score change. \\
Ridge & -3.754 & 0.000 & 0.000 & 888.000 & 0.000 & Cost threshold & Zero score through inactivity. \\
\bottomrule
\end{tabularx}
\caption{Exploratory Volume h20 fixed-forecast comparison at 3 bps. $S$ denotes a proxy-score point estimate; mapping parameters are selected on validation. This analysis uses a separate evaluation path: LightGBM's score of 0.629 is distinct from its $-0.072$ main score in Table~\ref{tab:clean_active}.}
\label{tab:wrapper_attribution}
\end{table*}

\subsection{Post-Hoc Sensitivity Envelope}

A separate analysis takes the maximum observed test score across available mapping variants for 26 model--panel pairs. It describes the range of observed mapping sensitivity. Because the maxima are selected after observing test results, they are not used for model or family selection.

\begin{figure}[t]
  \centering
  \includegraphics[width=\linewidth]{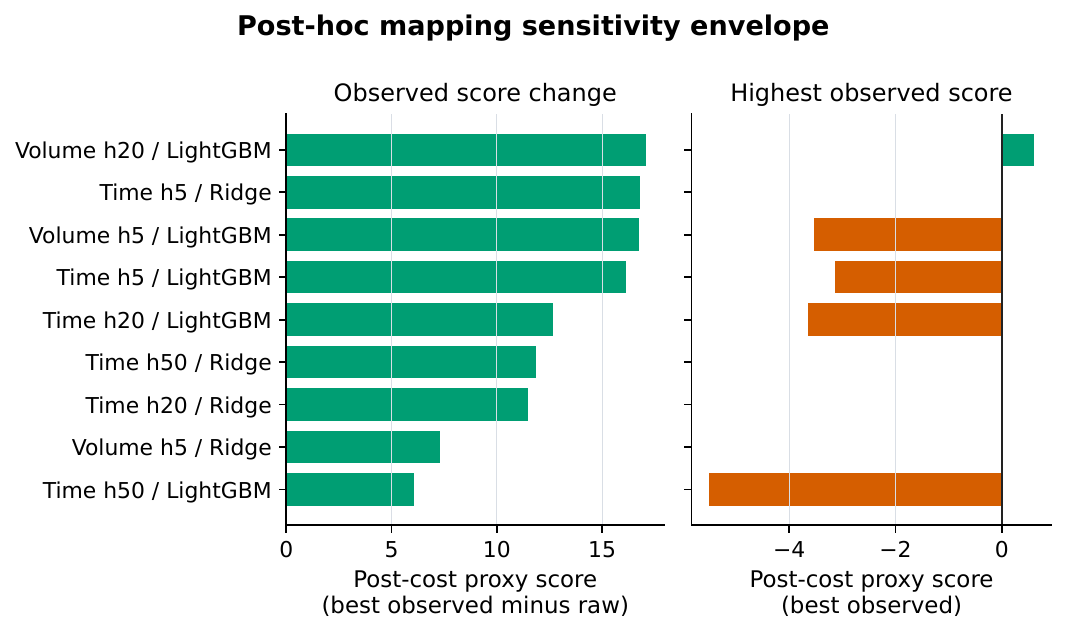}
  \caption{Largest changes in the post-hoc mapping sensitivity envelope. The left panel reports the difference between the highest observed and raw proxy scores; the right panel gives the corresponding maximum. These test-selected maxima describe observed sensitivity and are not validation-selected results.}
  \Description{A two-panel sensitivity plot showing the largest differences between the highest observed mapping scores and raw scores, alongside the corresponding maxima.}
  \label{fig:wrapper_sensitivity}
\end{figure}

Figure~\ref{fig:wrapper_sensitivity} displays the largest changes. Of the 26 maxima, 3 are positive, 2 move from a negative raw score to a positive maximum, 15 remain negative, and 8 select zero turnover. These outcomes distinguish improved point estimates from inactivity, but test selection prevents an unbiased estimate of improvement.

\subsection{Fee Sensitivity and Individual Intervals}

Table~\ref{tab:cost_ladder} summarizes leader changes and score signs across fee settings. Table~\ref{tab:day_block_ci} gives the available individual day-level intervals, including the separate Volume $h=20$ estimate. Neither table supplies paired inference for the model ranking.

\begin{table}[t]
\centering
\footnotesize
\setlength{\tabcolsep}{3pt}
\begin{tabularx}{\columnwidth}{@{}C{0.55cm}C{0.75cm}C{1.40cm}Y@{}}
\toprule
bps & Chg. & \thead{Top score\\$>0$} & Summary \\
\midrule
0 & 0 & 6 & No costs \\
1 & 5 & 6 & Low-cost setting \\
3 & 4 & 3 & Main setting \\
5 & 4 & 2 & Higher costs \\
10 & 4 & 0 & No positive leader \\
\bottomrule
\end{tabularx}
\caption{Aggregate sensitivity across fee settings. Chg. reports the number of leader changes; p.e. denotes a proxy-score point estimate. Thresholded actions are rebuilt at each fee, so the comparison measures joint mapping/cost sensitivity. Per-method fee-sensitivity results are unavailable.}
\label{tab:cost_ladder}
\end{table}

\begin{table}[t]
\centering
\scriptsize
\setlength{\tabcolsep}{3pt}
\renewcommand{\arraystretch}{1.15}
\begin{tabularx}{\columnwidth}{@{}L{1.50cm}C{1.05cm}C{1.05cm}Y@{}}
\toprule
Panel & \shortstack{Main\\score} & \shortstack{CI\\estimate} & 95\% interval \\
\midrule
Time h5 & -0.432 & -0.432 & [$-0.630$, $-0.239$] \\
Time h20 & 0.205 & 0.205 & [$-0.137$, $0.613$] \\
Time h50 & -0.207 & -0.207 & [$-0.529$, $0.096$] \\
Volume h5 & 0.069 & 0.069 & [$-0.174$, $0.325$] \\
Volume h20 & -0.072 & -0.149 & [$-0.331$, $0.012$] \\
Volume h50 & 0.056 & 0.056 & [$-0.256$, $0.378$] \\
\bottomrule
\end{tabularx}
\caption{Individual score intervals from 1,000 resamples of 15 daily scalar scores. Five interval estimates match the main values to rounding. Volume h20 uses a separate estimator; its interval does not apply to the $-0.072$ main score. Resampling daily scores does not resimulate return paths or compute paired differences.}
\label{tab:day_block_ci}
\end{table}

\section{Code and Data Availability}
\label{app:availability}

Code and result summaries are available at \url{https://github.com/computational-decision-lab/peg-bench}. The reference accounting version is commit \texttt{02c119b}, with the full identifier and file hashes supplied in the accompanying archive. Method-level summaries, full-precision mapping results, and reconstruction scripts support checking the reported tables without access to market feeds.

Raw licensed updates, processed market arrays, historical predictions, and action paths are not redistributed. The accompanying summaries permit reconstruction of rankings and mapping tables. Replaying historical score paths additionally requires matched forecasts, market targets, window indices, and per-run configurations; market-data access alone is insufficient.

\end{document}